\documentclass[journal=jctcce,manuscript=article]{achemso}
\setkeys{acs}{articletitle=true}
\usepackage{graphicx}
\usepackage{amsmath}
\usepackage{amsfonts}
\usepackage{amssymb}
\usepackage{amsthm}
\usepackage{braket}
\usepackage{multirow}
\usepackage{achemso}
\usepackage{bm}
\usepackage{booktabs}
\usepackage{comment}
\usepackage{mathtools}
\usepackage{upgreek}
\usepackage{siunitx}

\usepackage[normalem]{ulem}

\usepackage{adjustbox}
\usepackage{geometry}
\usepackage[utf8]{inputenc}
\newlength\tindent
\newcommand{\mat}[1]{\mathbf{#1}}

\newcommand{\Tr}{\mathrm{Tr}}

\usepackage{tikz}
\usetikzlibrary{positioning,arrows.meta,fit,backgrounds,calc}
\usepackage{sansmath}

\graphicspath{{img/}}

\author{Alberto Barlini}
\affiliation{Department of Physics, University of Rome Tor Vergata, and INFN, Via della Ricerca Scientifica 1, 00133, Rome, Italy}
\author{Tommaso Giovannini}
\affiliation{Department of Physics, University of Rome Tor Vergata, and INFN, Via della Ricerca Scientifica 1, 00133, Rome, Italy}
\email{tommaso.giovannini@uniroma2.it}

\title[]{Analytical Resonance Raman Spectra from Damped Response Theory: From Molecules to Plasmonic Systems}

\begin{document}

\begin{abstract}
We present the analytical formulation and implementation of Resonance Raman (RR) intensities within damped response theory at the time-dependent density functional theory level, in the short-time approximation. The nuclear derivatives of the complex polarizability are obtained without solving any response equation for the nuclear displacements, so that only three first-order and six static second-order response equations are needed for each incident frequency, independently of the system size. The method is applied to systems of increasing complexity, from \textit{trans}-1,3,5-hexatriene and anthracene to pyridine adsorbed on Ag$_{20}$, as a model for surface-enhanced Raman scattering (SERS), for which the approach is particularly suited because the plasmon-like band of the metal cluster arises from a large number of close-lying electronic transitions. In fact, the approach naturally accounts for overlapping electronic resonances, thus paving the way for the analytical \textit{ab initio} simulation of RR and SERS of complex systems.
\end{abstract}

\begin{tocentry}
  \centering
  \includegraphics[]{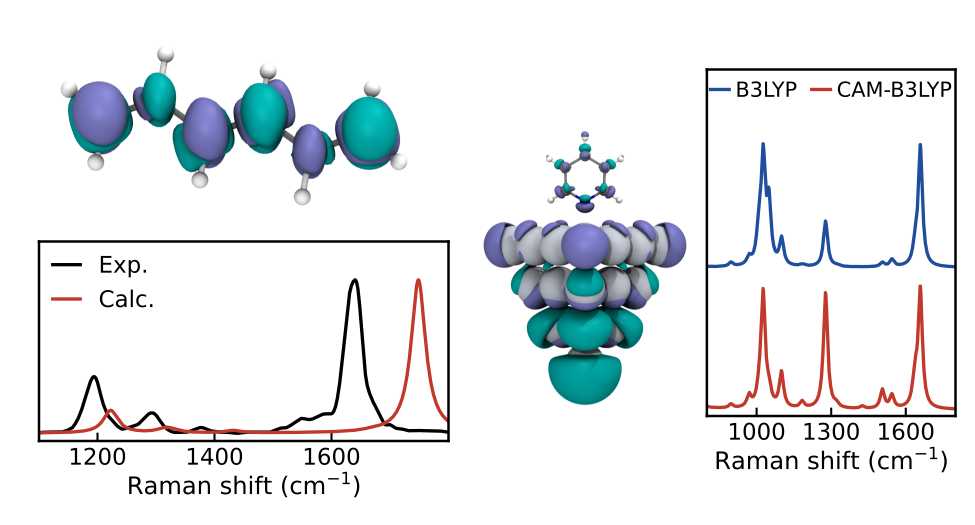}
\end{tocentry}

\newpage
\section{Introduction}

Resonance Raman (RR) spectroscopy is a powerful technique for investigating the structural and dynamical properties of electronic excited states.\cite{myers1996,kelley2008} In fact, generally weak Raman scattering cross section can be enhanced by several orders of magnitude when the frequency of the incident light matches the condition of resonance with molecular electronic excited states or even with localized surface plasmon excitations.\cite{efremov_achievements_2008,Jensen2005TheoryMethodCalculating,mohammed_resonance_2009,mohammed2009pccp,jensen_resonance_2006,jensen2006pyridine,itoh_between_2021} For this reason, RR has found widespread applications ranging from materials and condensed matter,\cite{tang_resonant_2008,rybachuk_resonant_2008,shim_resonance_2008} to detection of substances in gas phase or interacting with substrates,\cite{langer2019present} and to the characterization of biomolecular structures, dynamics, and reaction mechanisms.\cite{efremov_achievements_2008,wachtler_analysis_2012,itoh_between_2021,kim_resonance_2010,buhrke_probing_2020,mchale_subpicosecond_2001}

From the theoretical point of view, modeling RR is particularly challenging because excited states and vibrational motions are inherently coupled.\cite{santoro2011effective,egidi2013robust,avila2013duschinsky,guthmuller2016,petrenko2007,baiardi_general_2014,baiardi2016general,Jensen2005TheoryMethodCalculating,jensen_resonance_2006,mohammed2009pccp,rappoport2011simplified,ashtari-jafari_efficient_2022,Cappelli15_174101,vidal2016can} Within the Kramers--Heisenberg--Dirac (KHD) formalism,\cite{kramers1925,dirac1927} RR intensities are expressed in terms of the transition polarizability tensor, which in the time-independent (TI) picture is obtained through a sum-over-states (SOS) expression including all the vibronic levels of the electronic states involved.\cite{santoro2011effective,egidi2013robust,guthmuller2016} Within the Born--Oppenheimer approximation, such a tensor is decomposed into Franck--Condon (FC) and Herzberg--Teller (HT) contributions,\cite{albrecht1961} whose evaluation requires the excited-state potential energy surfaces (PESs) of all resonant states and a large number of vibronic integrals.\cite{guthmuller2016,rappoport2011simplified,bloino2016aiming,gomez2022unlocking} Such contributions can be efficiently selected by prescreening techniques, which also allow Duschinsky mixing and interference between multiple resonances to be included.\cite{Santoro2008EffectiveMethodComputation,santoro2011effective,egidi2013robust,avila2013duschinsky} Equivalently, in the time-dependent (TD) formalism,\cite{lee1979,heller1981,heller1982} RR scattering is described through the propagation of a vibrational wavepacket on the excited-state PES, thus avoiding the explicit sum over intermediate vibrational states.\cite{tannor1982,myers1996,petrenko2007,baiardi_general_2014,baiardi2016general} In both cases, however, excited-state geometries, gradients, and Hessians are needed, whose evaluation becomes computationally demanding for large systems,\cite{santoro2016going,petrenko2007,ashtari-jafari_efficient_2022} and each resonant state has to be explicitly characterized, so that the application to spectral regions with a high density of excited states becomes particularly challenging.\cite{avila2013duschinsky}

An alternative route is provided by complex response theory.\cite{Jensen2005TheoryMethodCalculating,mohammed_resonance_2009,mohammed2009pccp,guthmuller2016,norman2018principles,helgaker2012recent,Casida95_155,rice1990frequency} Within the short-time approximation to the KHD expression, RR intensities are obtained, as in the non-resonant Placzek theory, from the geometric derivatives of the complex polarizability,\cite{long2002raman,myers1997resonance,Jensen2005TheoryMethodCalculating,walter2019ab} accounting for the excited-state lifetime through a damping parameter.\cite{norman2001nonlinear,Jensen2005FiniteLifetimeEffects,Norman2005NonlinearResponseTheory,kristensen2009} The resulting damped response theory, also known as the complex polarization propagator (CPP) approach, has been derived for time-dependent Hartree--Fock (TDHF), time-dependent density functional theory (TDDFT), and correlated wavefunction methods,\cite{Norman2005NonlinearResponseTheory,kristensen2009,norman2011perspective,norman2018principles} and implicitly includes all excited states, thus naturally accounting for multiple and overlapping resonances without any explicit characterization of excited-state PESs,\cite{Jensen2005TheoryMethodCalculating,mohammed2009pccp,santoro2016going} although vibronic progressions, overtones, and combination bands are not described.\cite{santoro2011effective,egidi2013robust,baiardi_general_2014,guthmuller2016} CPP has been successfully applied to the RR spectra of medium-to-large molecules,\cite{jensen_resonance_2006,jensen2007rroa,mohammed2009pccp} also in solution,\cite{gomez2023uv,giovannini2025modeling} and of molecules adsorbed on metal clusters.\cite{jensen2006pyridine,mohammed_resonance_2009,jensen2008electronic,morton2011discrete,itoh_between_2021} However, the geometric derivatives of the complex polarizability are generally computed by finite differences,\cite{Jensen2005TheoryMethodCalculating,mohammed2009pccp,gomez2022unlocking,gomez2023uv} which require solving the damped response equations at $6N$ displaced geometries ($N$ is the number of atoms) for each incident frequency, rapidly becoming the calculation bottleneck as the system size increases.

In this work, we tackle this problem by presenting an analytical derivation and implementation of RR intensities within the CPP framework at the TDDFT level. Our approach extends to the resonant regime the analytical schemes developed for the geometric derivatives of the real, frequency-dependent polarizability.\cite{amos.1986,pulay.1983,osamura.1986,frisch.1990,helgaker2012recent,barone2011computational,quinet_time-dependent_2001,Rappoport2007LagrangianApproachMolecular,Coriani2010AtomicOrbitalBased,liegeois.2007} The derivatives of the complex polarizability are formulated in terms of the complex perturbed densities obtained by solving the damped TDDFT response equations at the reference geometry only,\cite{Norman2005NonlinearResponseTheory,kristensen2009,Jensen2005FiniteLifetimeEffects} thus avoiding both the $6N$ displaced calculations and any dependence on the displacement step, which is particularly delicate close to resonance. As a consequence, RR spectra are obtained at a computational cost comparable to that of analytical non-resonant Raman calculations, and Raman excitation profiles are computed by scanning the incident frequency. These features are particularly relevant for surface-enhanced Raman scattering (SERS),\cite{langer2019present,le2008principles,campion1998surface,kneipp1997single,nie1997probing,itoh_between_2021} where the incident light can be resonant with excitations of the metal, of the adsorbed molecule, or with molecule--metal charge-transfer states.\cite{lombardi1986charge,arenas1996charge,morton2009understanding,jensen2008electronic,chen2020interpreting} In molecule--metal systems, such excitations form a dense manifold that is hardly tractable by TI and TD vibronic approaches,\cite{santoro2011effective,egidi2013robust,avila2013duschinsky,baiardi_general_2014} while the dependence of the enhancement on the incident frequency is the main fingerprint of the electromagnetic and chemical mechanisms.\cite{jensen2006pyridine,mohammed_resonance_2009,morton2009understanding,jensen2008electronic,morton2011discrete} Since all excited states are implicitly included in the CPP response, the present approach naturally describes these regimes.

The paper is organized as follows. After presenting the theory, we validate the method on \textit{trans}-1,3,5-hexatriene (THT) for both absorption and RR spectra (Sec.~\ref{subsec:tht}). We then apply it to anthracene and to a molecule--metal cluster model of SERS, where the incident light is resonant with a large number of excitations. Summary and conclusions end the manuscript.

\section{Theory} \label{sec:theory}

In the Placzek approximation,\cite{long2002raman} for a vibrational normal mode $k$ with the associated normal coordinate $Q_k$, the Raman intensity $I_k$ is proportional to the squared modulus of the derivative of the complex polarizability tensor $\alpha$ with respect to $Q_k$:
\begin{equation}
    I_k (\omega) \propto \left|\frac{\partial \alpha(-\omega;\omega)}{\partial Q_k} \right|^2
\end{equation}
where $\omega$ is the frequency of the incident laser. Within the short-time approximation, the RR intensities can be computed by differentiating the damped polarizability at complex frequency $z = \omega + i\Gamma$,\cite{norman2001nonlinear,Norman2005NonlinearResponseTheory,kristensen2009,Jensen2005FiniteLifetimeEffects,Jensen2005TheoryMethodCalculating,mohammed2009pccp,mattiat2018efficient} with respect to the normal modes. In this section, we first briefly recall the theoretical foundations of damped response theory for evaluating the molecular polarizability at the TDDFT level, and we then derive the analytical expression of its nuclear derivatives for the analytical evaluation of RR intensities. Remarkably, far from resonance, the formulation reduces to the analytical evaluation of Raman intensities.\cite{amos.1986,frisch.1990,quinet_time-dependent_2001,Rappoport2007LagrangianApproachMolecular,Coriani2010AtomicOrbitalBased,pikulova2026efficient}

\subsection{Damped polarizability}

Throughout the following derivation, we denote the real atom-centered atomic orbital (AO) basis functions by $\chi_\mu(\mathbf{r})$, with indices $\mu,\nu,\rho,\sigma,\tau,\upsilon$, and the molecular orbitals (MOs) by $\phi_p(\mathbf{r})$. The indices $i,j$, $a,b,c$, and $p,q$ label occupied, virtual, and generic MOs, respectively. 

For a closed-shell system, the Kohn--Sham (KS) energy for a generic range-separated DFT functional can be defined as:
\begin{equation}
    E[\mat{D}] = \Tr[\mat{h}\,\mat{D}] + \frac{1}{2}\Tr[\mat{D}\,\mat{G}(\mat{D})] + E_{xc}[\mat{D}] + V_{nn}
    \label{eq:E}
\end{equation}
where $\mat{D}$ is the ground-state density matrix, $\mat{h}$ is the one-electron Hamiltonian, $V_{nn}$ the nuclear repulsion, $E_{xc}$ the exchange-correlation (XC) energy, and $\mat{G}(\mat{D})$ is the two-electron term, which reads:
\begin{equation}
    G_{\mu\nu}(\mat{D}) = \sum_{\rho\sigma}\left[ g_{\mu\nu\rho\sigma} - \frac{c_{\text{x}}}{2}\, g_{\mu\rho\sigma\nu} - \frac{c_{\text{LR}}}{2}\, g^{\text{LR}}_{\mu\rho\sigma\nu} \right] D_{\rho\sigma}
    \label{eq:G}
\end{equation}
where $g_{\mu\nu\rho\sigma}$ are the two-electron integrals in Mulliken notation, $c_{\text{x}}$ is the fraction of exact exchange, $g^{\text{LR}}_{\mu\nu\rho\sigma}$ are the long-range integrals ($\mathrm{erf}(\gamma_{\text{RS}}r_{12})/r_{12}$), and $c_{\text{LR}}$ is the additional fraction of exact exchange at long range for range-separated functionals.\cite{iikura2001long,yanai2004camb3lyp,chai2008long} The Fock matrix $\mat{F}$ is obtained by differentiating Eq.~\eqref{eq:E} with respect to the density matrix, yielding:
\begin{equation}
    \mat{F} = \mat{h} + \mat{G}(\mat{D}) + \mat{V}^{xc}
\end{equation}
where $\mat{V}^{xc}$ is the XC potential. Within the CPP approach, the damped polarizability is calculated as:\cite{norman2001nonlinear,Norman2005NonlinearResponseTheory,kristensen2009,Jensen2005FiniteLifetimeEffects,norman2011perspective,norman2018principles}
\begin{equation}
    \alpha_{\lambda\kappa}(-z;z) = -\Tr\big[\mat{V}^\lambda\mat{D}^\kappa(z)\big]
    \label{eq:alpha}
\end{equation}
where $V^\lambda_{\mu\nu} = \bra{\chi_\mu} r_\lambda \ket{\chi_\nu}$ are the dipole integrals along the $\lambda$ direction, which correspond to the derivative of the Fock matrix with respect to the electric field at fixed density, and $\mat{D}^\kappa(z)$ is the first-order density matrix along the $\kappa$ direction at the complex frequency $z$:
\begin{equation}
    D^\kappa_{\mu\nu}(z) = 2\sum_{ia}\left( C_{\mu a}\,X^\kappa_{ai}\,C_{\nu i} + C_{\mu i}\,Y^\kappa_{ai}\,C_{\nu a} \right)
    \label{eq:D1p}
\end{equation}
where $\mat{C}$ collects the MO coefficients. The response vectors $\mat{X}^\kappa$ and $\mat{Y}^\kappa$ are obtained from the solution of the time-dependent coupled perturbed Kohn--Sham (TD-CPKS) equations:\cite{Casida95_155,Baerends95_9347,van1999implementation,rice1990frequency,Rice1991CalculationFrequencyDependent,norman2018principles}
\begin{equation}
    \left[\begin{pmatrix} \mat{A} & \mat{B} \\ \mat{B} & \mat{A} \end{pmatrix}
    - z \begin{pmatrix} \mat{1} & \mat{0} \\ \mat{0} & -\mat{1} \end{pmatrix} \right] \begin{pmatrix} \mat{X}^\kappa \\ \mat{Y}^\kappa \end{pmatrix}
    = - \begin{pmatrix} \mat{V}^\kappa \\ \mat{V}^\kappa \end{pmatrix}
    \label{eq:tdcpks_full}
\end{equation}
where $\mat{A}$ and $\mat{B}$ read:
\begin{align}
    A_{ai,bj} &= (\varepsilon_a - \varepsilon_i)\,\delta_{ab}\delta_{ij} + 2\,g_{aibj} - c_{\text{x}}\,g_{abij} \nonumber \\
    & \quad - c_{\text{LR}}\,g^{\text{LR}}_{abij} + 2f^{xc}_{ai,bj} \\
    B_{ai,bj} &= 2\,g_{aibj} - c_{\text{x}}\,g_{ajbi} - c_{\text{LR}}\,g^{\text{LR}}_{ajbi} + 2f^{xc}_{ai,bj}
\end{align}
where $\varepsilon_a$ and $\varepsilon_i$ are the virtual and occupied MO energies, respectively, and $f^{xc}_{ai,bj}$ is the XC kernel, i.e. the second derivative of $E_{xc}$ with respect to the density matrix, in the MO basis.\cite{Casida95_155,van1999implementation} Eq.~\eqref{eq:tdcpks_full} can be solved in a reduced form as:\cite{Casida95_155,van1999implementation,Jensen2005FiniteLifetimeEffects}
\begin{align}
    &\left[(\mat{A}-\mat{B})(\mat{A}+\mat{B}) - z^2\right](\mat{X}^\kappa + \mat{Y}^\kappa) = -2(\mat{A}-\mat{B})\,\mat{V}^\kappa \label{eq:tdcpks} \\
    &\mat{X}^\kappa - \mat{Y}^\kappa = \frac{1}{z}\left[(\mat{A}+\mat{B})(\mat{X}^\kappa+\mat{Y}^\kappa) + 2\mat{V}^\kappa\right]
\end{align}

Since changing the sign of $z$ in Eq.~\eqref{eq:tdcpks_full} exchanges $\mat{X}^\kappa$ and $\mat{Y}^\kappa$, the density matrix at $-z$ can be written as $D^\kappa_{\mu\nu}(-z) = D^\kappa_{\nu\mu}(z)$. Therefore, $\mat{D}^\kappa(\pm z) = \mat{D}^{\kappa(s)} \pm \mat{D}^{\kappa(a)}$, where the symmetric and antisymmetric parts of $\mat{D}^\kappa(z)$ read:
\begin{align}
    D^{\kappa(s)}_{\mu\nu} &= \sum_{ia}\big(X^\kappa_{ai}+Y^\kappa_{ai}\big)\left( C_{\mu a}C_{\nu i} + C_{\mu i}C_{\nu a} \right) \label{eq:Ds}\\
    D^{\kappa(a)}_{\mu\nu} &= \sum_{ia}\big(X^\kappa_{ai}-Y^\kappa_{ai}\big)\left( C_{\mu a}C_{\nu i} - C_{\mu i}C_{\nu a} \right) \label{eq:DA}
\end{align}
Since $\mat{V}^\lambda$ is symmetric, only $\mat{D}^{\kappa(s)}$ contributes to Eq.~\eqref{eq:alpha}. $\mat{D}^{\kappa(a)}$ vanishes in the static limit, but it is needed for the nuclear derivatives of the polarizability. Finally, since $\alpha_{\lambda\kappa}(-z;z) = \alpha_{\kappa\lambda}(-z;z)$, only six independent components ($\lambda \leq \kappa$) need to be differentiated to obtain the RR spectra.

\subsection{Nuclear derivatives of the damped polarizability}

Differentiating Eq.~\eqref{eq:alpha} directly with respect to a Cartesian coordinate $x$ of nucleus $K$ gives:
\begin{align}
    \frac{\partial \alpha_{\lambda\kappa}(-z;z)}{\partial x} & = -\Tr\big[\mat{V}^{\lambda x}\mat{D}^{\kappa(s)}\big] \nonumber \\ 
                                                            & \quad - \Tr\Big[\mat{V}^\lambda\,\frac{\partial \mat{D}^{\kappa(s)}}{\partial x}\Big]
    \label{eq:alpha_direct}
\end{align}
where $\mat{V}^{\lambda x}$ is the derivative of the dipole integrals with respect to $x$, and the last term contains the response of $\mat{D}^{\kappa(s)}$ to the nuclear displacement, which would need to be calculated for all $3N$ nuclear coordinates. To avoid this, we exchange the order of differentiation and calculate the polarizability derivatives as second derivatives of the molecular gradient with respect to the electric field, so that only the response to the field is needed:\cite{amos.1986,frisch.1990,quinet_time-dependent_2001,Rappoport2007LagrangianApproachMolecular,Coriani2010AtomicOrbitalBased,liegeois.2007}
\begin{equation}
    \frac{d\alpha_{\lambda\kappa}(-\omega;\omega)}{d x} = -\frac{d^2}{d\mathcal{E}_\lambda(-\omega)\,d\mathcal{E}_\kappa(\omega)}\left(\frac{d\{Q\}_{\mathcal{T}}}{dx}\right)
    \label{eq:interchange}
\end{equation}
where $\mathcal{E}_\lambda(\pm\omega)$ are the amplitudes of the field $\mathcal{E}_\lambda(t) = \mathcal{E}_\lambda(\omega)e^{-i\omega t} + \mathcal{E}_\lambda(-\omega)e^{i\omega t}$, and $\{Q\}_{\mathcal{T}}$ is the quasienergy averaged over the period $\mathcal{T} = 2\pi/\omega$, which formally replaces the energy for a dynamic field.\cite{christiansen1998,norman2018principles,helgaker2012recent} Remarkably, the associated damped quantities are obtained by replacing $\omega$ with $z$.\cite{kristensen2009,Norman2005NonlinearResponseTheory,norman2011perspective} The gradient of the quasienergy reads:\cite{thorvaldsen2008,Coriani2010AtomicOrbitalBased}
\begin{align}
    \frac{d\{Q\}_{\mathcal{T}}}{dx} & = \Big\{ \Tr\big[\mat{h}^{x}\mat{D}\big] + \frac{1}{2}\Tr\big[\mat{D}\,\mat{G}^{x}(\mat{D})\big] + E^{x}_{xc} \nonumber \\
    & \qquad + \sum_\lambda\mathcal{E}_\lambda(t)\Tr\big[\mat{V}^{\lambda x}\mat{D}\big] - \Tr\big[\mat{W}\mat{S}^{x}\big] \Big\}_{\mathcal{T}} \nonumber \\
    & \quad + V^{x}_{nn}
    \label{eq:gradient}
\end{align}
where $\mat{D}(t)$ is the time-dependent density matrix, $\mat{h}^{x}$, $\mat{S}^{x}$, and $V^{x}_{nn}$ are the derivatives of the one-electron Hamiltonian, overlap matrix $\mat{S}$, and nuclear repulsion with respect to $x$, $\mat{G}^{x}$ is defined as in Eq.~\eqref{eq:G} with the two-electron integrals replaced by their derivatives, and $E^{x}_{xc}$ is the derivative of the XC energy at fixed $\mat{D}$. $\mat{W}(t)$ is the time-dependent energy-weighted density matrix, which reads:
\begin{equation}
    \mat{W}(t) = \frac{1}{2}\mat{D}\mat{F}\mat{D} + \frac{i}{4}\big(\dot{\mat{D}}\mat{S}\mat{D} - \mat{D}\mat{S}\dot{\mat{D}}\big)
    \label{eq:Wt}
\end{equation}
where $\mat{F}(t)$ is the time-dependent KS matrix, which includes the interaction with the electric field, and the overdot denotes differentiation with respect to time. In the absence of the field, the second term vanishes and Eq.~\eqref{eq:gradient} reduces to the usual KS molecular gradient.\cite{pulay.1983,frisch.1990,helgaker2012recent,helgaker2014molecular}

We can now differentiate Eq.~\eqref{eq:gradient} with respect to $\mathcal{E}_\lambda(-\omega)$ and $\mathcal{E}_\kappa(\omega)$ at zero field. Because of the time average, only time-independent terms survive, obtaining:
\begin{equation}
    \begin{split}
        \frac{d\alpha_{\lambda\kappa}(-z;z)}{d x} = & -\Tr\big[\mat{V}^{\lambda x}\mat{D}^{\kappa(s)}\big] - \Tr\big[\mat{V}^{\kappa x}\mat{D}^{\lambda(s)}\big] \\
        & - \Tr\big[\mat{h}^{x}\mat{D}^{\lambda\kappa}\big] - \Tr\big[\mat{D}^{\lambda\kappa}\,\mat{G}^{x}(\mat{D})\big] \\
        & - \Tr\big[\mat{D}^{\lambda}(-z)\,\mat{G}^{x}\big(\mat{D}^{\kappa}(z)\big)\big] - E^{\lambda\kappa x}_{xc} \\ 
        & + \Tr\big[\mat{W}^{\lambda\kappa}\mat{S}^{x}\big]
    \end{split}
    \label{eq:Eabx_explicit}
\end{equation}
where $\mat{D}^{\lambda\kappa}$ and $\mat{W}^{\lambda\kappa}$ are the time-independent second-order density and energy-weighted density matrices, and $E^{\lambda\kappa x}_{xc}$ is the XC contribution, which is fully accounted for in our implementation, including the grid derivatives (see the derivation in Sec.~S1 of the Supporting Information, SI). By separating the symmetric and antisymmetric parts of the first-order density matrices, $\Tr[\mat{D}^{\lambda}(-z)\,\mat{G}^{x}(\mat{D}^{\kappa}(z))] = \Tr[\mat{D}^{\lambda(s)}\,\mat{G}^{x}(\mat{D}^{\kappa(s)})] - \Tr[\mat{D}^{\lambda(a)}\,\mat{G}^{x}(\mat{D}^{\kappa(a)})]$, where only the exchange integrals contribute to the last term, because the electron density associated with an antisymmetric matrix is zero. Note that $\mat{D}^{\lambda\kappa}$ and $\mat{W}^{\lambda\kappa}$ are in general not symmetric at finite frequency. However, they are contracted with symmetric matrices ($\mat{h}^x$, $\mat{G}^x(\mat{D})$, and $\mat{S}^x$), so that their antisymmetric parts do not contribute to Eq.~\eqref{eq:Eabx_explicit}. For this reason, in the following $\mat{D}^{\lambda\kappa}$ denotes the symmetric part only. 

Eq.~\eqref{eq:Eabx_explicit} does not contain any nuclear response, but it depends on $\mat{D}^{\lambda\kappa}$, which in general requires the solution of second-order response equations. Since the polarizability derivative is a third-order property, these equations could be avoided by exploiting the $2n+1$ rule, i.e. only the first-order responses are needed, including those to the $3N$ nuclear displacements.\cite{pulay.1983,frisch.1990,rice1990frequency,Rice1991CalculationFrequencyDependent,helgaker2012recent} The latter do not depend on the external frequency $\omega$: thus, this strategy is convenient when many incident frequencies are considered. However, the number of equations increases with the size of the system. In this work, we instead calculate $\mat{D}^{\lambda\kappa}$ explicitly. This requires the solution of six additional equations for each incident frequency, one for each pair $\lambda\kappa$, but their number does not depend on the size of the system, and the RR intensities can be calculated independently of the Hessian, which can thus be obtained at any level of theory.

We therefore move to the construction of the second-order density matrix. The occupied-occupied and virtual-virtual blocks of $\mat{D}^{\lambda\kappa}$ are obtained from the first-order solutions, without solving any response equation, by differentiating the idempotency condition $\mat{D}\mat{S}\mat{D} = 2\mat{D}$ twice with respect to the fields:\cite{osamura.1986,pulay.1983,frisch.1990,quinet_time-dependent_2001}
\begin{align}
    D^{\lambda\kappa}_{ij} &= -\sum_{a}\left( X^\lambda_{ai}X^\kappa_{aj} + X^\kappa_{ai}X^\lambda_{aj} + Y^\lambda_{ai}Y^\kappa_{aj} + Y^\kappa_{ai}Y^\lambda_{aj} \right) \label{eq:Poo}\\
    D^{\lambda\kappa}_{ab} &= \sum_{i}\left( X^\lambda_{ai}X^\kappa_{bi} + X^\kappa_{ai}X^\lambda_{bi} + Y^\lambda_{ai}Y^\kappa_{bi} + Y^\kappa_{ai}Y^\lambda_{bi} \right) \label{eq:Pvv}
\end{align}
The virtual-occupied block, $D^{\lambda\kappa}_{ai} = D^{\lambda\kappa}_{ia} = 2U^{\lambda\kappa}_{ai}$, is instead obtained from the equation of motion of the density matrix, which in the MO basis reads $i\dot{\mat{D}} = \mat{F}\mat{D} - \mat{D}\mat{F}$. Since $\mat{D}^{\lambda\kappa}$ does not depend on time, the left-hand side does not contribute, and $\mat{U}^{\lambda\kappa}$ is the solution of static second-order CPKS equations:\cite{osamura.1986,frisch.1990,rice1990frequency,quinet_time-dependent_2001,quinet.2001,Rappoport2007LagrangianApproachMolecular,ringholm2014}
\begin{equation}
    \sum_{bj} (A+B)_{ai,bj}\, U^{\lambda\kappa}_{bj} = - Q^{\lambda\kappa}_{ai} - \frac{1}{2} R^{\lambda\kappa}_{ai}
    \label{eq:second_order_cpks}
\end{equation}
where $\mat{Q}^{\lambda\kappa}$ is the virtual-occupied block of the second-order KS matrix:
\begin{align}
    F^{\lambda\kappa}_{\mu\nu} = & G_{\mu\nu}\big(\mat{D}^{\lambda\kappa}\big) + \sum_{\tau\upsilon} f^{xc}_{\mu\nu,\tau\upsilon}\,D^{\lambda\kappa}_{\tau\upsilon} \nonumber \\ 
    & + \sum_{\tau\upsilon}\sum_{\rho\sigma} k^{xc}_{\mu\nu,\tau\upsilon,\rho\sigma}\,D^{\lambda(s)}_{\tau\upsilon}D^{\kappa(s)}_{\rho\sigma}
    \label{eq:F2}
\end{align}
evaluated by including only the blocks of $\mat{D}^{\lambda\kappa}$ in Eqs.~\eqref{eq:Poo} and \eqref{eq:Pvv}, and $k^{xc}_{\mu\nu,\tau\upsilon,\rho\sigma}$ is the third derivative of $E_{xc}$ with respect to the density matrix.\cite{van1999implementation,ringholm2014} $\mat{R}^{\lambda\kappa}$ collects the products of first-order quantities:
\begin{equation}
    \begin{split}
        R^{\lambda\kappa}_{ai} = & \sum_c \Big[ F^{\lambda}_{ac}(-z)\,X^\kappa_{ci} + F^{\lambda}_{ac}(z)\,Y^\kappa_{ci} \Big] \nonumber \\
        & - \sum_j \Big[ X^\kappa_{aj}\,F^{\lambda}_{ji}(-z) + Y^\kappa_{aj}\,F^{\lambda}_{ji}(z) \Big] \\
        & + \sum_c \Big[ F^{\kappa}_{ac}(-z)\,X^\lambda_{ci} + F^{\kappa}_{ac}(z)\,Y^\lambda_{ci} \Big] \\
        & - \sum_j \Big[ X^\lambda_{aj}\,F^{\kappa}_{ji}(-z) + Y^\lambda_{aj}\,F^{\kappa}_{ji}(z) \Big]
    \end{split}
    \label{eq:R2}
\end{equation}
where $\mat{F}^\kappa(z)$ is the first-order KS matrix:\cite{rice1990frequency,Rice1991CalculationFrequencyDependent}
\begin{align}
    F^\kappa_{\mu\nu}(z) = & V^\kappa_{\mu\nu} + G_{\mu\nu}\big(\mat{D}^{\kappa}(z)\big) \nonumber \\
    & + \sum_{\tau\upsilon} f^{xc}_{\mu\nu,\tau\upsilon}\,D^{\kappa(s)}_{\tau\upsilon}
    \label{eq:F1}
\end{align}
Since the electron density associated with $\mat{D}^{\kappa(a)}$ is zero, the latter enters $\mat{F}^\kappa(z)$ only through the exchange terms of $\mat{G}$. Similarly to the density matrix, $F^\kappa_{\mu\nu}(-z) = F^\kappa_{\nu\mu}(z)$, so that only the matrices at $z$ need to be built.

Finally, once $\mat{U}^{\lambda\kappa}$ has been computed, $\mat{F}^{\lambda\kappa}$ is calculated from Eq.~\eqref{eq:F2} with the complete $\mat{D}^{\lambda\kappa}$, and the second field derivative of Eq.~\eqref{eq:Wt} reads:\cite{thorvaldsen2008,Coriani2010AtomicOrbitalBased}
\begin{equation}
    \begin{split}
    \mat{W}^{\lambda\kappa} = & \frac{1}{2} \Big[  \mat{D}^{\lambda\kappa}\mat{F}\mat{D} + \mat{D}\mat{F}\mat{D}^{\lambda\kappa} + \mat{D}\mat{F}^{\lambda\kappa}\mat{D} \\
    & \quad + \mat{D}^{\lambda}(-z)\,\mat{F}^{\kappa}(z)\,\mat{D} + \mat{D}\,\mat{F}^{\kappa}(z)\,\mat{D}^{\lambda}(-z) \\
    & \quad + \mat{D}^{\kappa}(z)\,\mat{F}^{\lambda}(-z)\,\mat{D} + \mat{D}\,\mat{F}^{\lambda}(-z)\,\mat{D}^{\kappa}(z) \\
    & \quad + \mat{D}^{\lambda}(-z)\,\mat{F}\,\mat{D}^{\kappa}(z) + \mat{D}^{\kappa}(z)\,\mat{F}\,\mat{D}^{\lambda}(-z) \Big] \\
    & - \frac{z}{2}\Big[ \mat{D}^{\lambda}(-z)\,\mat{S}\,\mat{D}^{\kappa}(z) - \mat{D}^{\kappa}(z)\,\mat{S}\,\mat{D}^{\lambda}(-z) \Big]
    \end{split}
    \label{eq:Wlk}
\end{equation}
where the last term arises from the time derivatives in Eq.~\eqref{eq:Wt} and does not contribute in the static limit.

\begin{figure}[!hbpt]
    \centering
    \includegraphics[width=.5\textwidth]{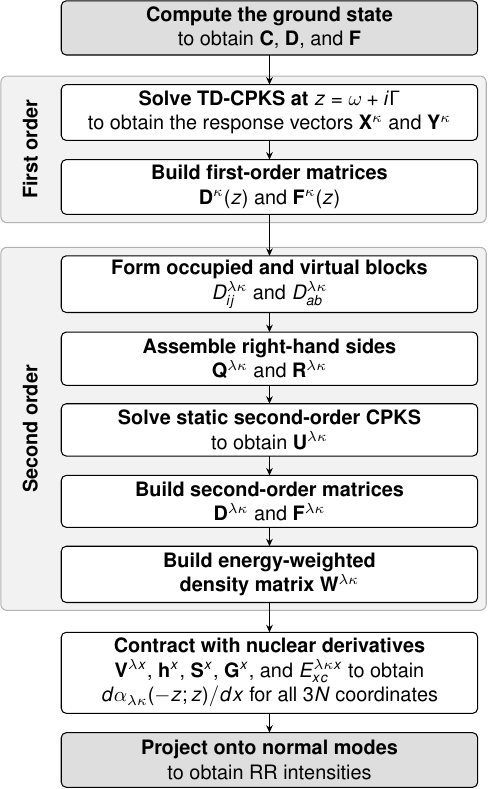}
    \caption{Computational protocol for the analytical evaluation of RR spectra.}
    \label{fig:rr_flowchart}
\end{figure}

To summarize, the evaluation of the RR intensities requires the solution of the TD-CPKS equations at $z$ for three field directions, which are anyway needed for the polarizability, and of the static Eq.~\eqref{eq:second_order_cpks} for the six pairs $\lambda\kappa$. All the remaining terms are contractions of the derivative integrals with matrices that do not depend on $x$, with a cost comparable to that of a ground-state gradient for each pair. The complete algorithm is summarized in Fig.~\ref{fig:rr_flowchart}.

\section{Computational details} \label{sec:compdet}

The analytical evaluation of RR intensities is implemented in a development version of the $e^T$ 2.0 program,\cite{eT2020,eT_2026} and is tested on three systems of increasing complexity, namely \textit{trans}-1,3,5-hexatriene (THT), anthracene, and pyridine adsorbed on a Ag$_{20}$ cluster. In THT, the resonance involves a single and well-separated bright state, \cite{myers_excited-state_1989} while in anthracene, the bright state lies within a denser manifold of excited states, so that the RR intensities can also be affected by various excited states, also depending on the incident frequency.\cite{efremov_strong_2006} Pyridine on Ag$_{20}$ is instead a prototypical model for surface-enhanced Raman scattering (SERS),\cite{jensen2006pyridine,giovannini2025nanomaterials} for which the present analytical formulation based on CPP is particularly useful, since the plasmon-like band of the cluster arises from the superposition of many close-lying electronic transitions, for which vibronic approaches become rapidly unfeasible. 

For THT and anthracene, geometry optimizations, harmonic frequency calculations, TDDFT, CPP, and RR calculations are performed with the PBE0\cite{adamo1999pbe0} and CAM-B3LYP\cite{yanai2004camb3lyp} functionals and the aug-cc-pVDZ basis set.\cite{dunning1989,kendall1992} For each functional, all RR spectra are computed at the equilibrium geometry and with the normal modes obtained at the same level of theory. For all CPP and RR calculations performed to obtain the corresponding spectra, a damping parameter $\Gamma = 0.004$~a.u. is used, in line with previous studies,\cite{jensen2006pyridine,Jensen2005TheoryMethodCalculating,jensen_resonance_2006,lafiosca2023qm} except where specified. The initial structures of the pyridine adsorbed on Ag$_{20}$ are taken from Ref.~\citenum{jensen2006pyridine}, and optimized at the B3LYP level,\cite{becke1993b3lyp,stephens1994ab} including Grimme's D4 dispersion correction,\cite{caldeweyher2019d4} using the 6-31+G* basis set for pyridine~\cite{hehre1972,hariharan1973,clark1983} and the LANL2DZ basis set and effective core potential for Ag,\cite{hay1985lanl2dz} by keeping the Ag$_{20}$ cluster frozen. Pyridine harmonic frequencies are computed at the same level of theory within the Partial Hessian Vibrational Approximation (PHVA).\cite{head1997computation,ghysels2008calculating,vester2024assessing} A single, negligible, imaginary frequency (16.9$i$~cm$^{-1}$) is found for the V-complex. The CPP and RR calculations are performed with the B3LYP and CAM-B3LYP\cite{yanai2004camb3lyp} functionals combined with either the 6-31+G* or the aug-cc-pVDZ basis for pyridine, and the LANL2DZ basis set and effective core potential for Ag. Exchange-correlation contributions are evaluated with the LibXC library (version 7.1.2),\cite{lehtola2018libxc,marques2012libxc} on a Becke-partitioned molecular grid\cite{becke1988multicenter} with a second-kind Gauss--Chebyshev radial quadrature (threshold $10^{-6}$)\cite{krack1998} and Lebedev angular grids of order 15--30.\cite{lebedev1999quadrature}

\begin{table}[!htbp]
  \centering
  \caption{Analytical and numerical RR activities (\AA$^4$/amu) for THT in the gas-phase computed at the CAM-B3LYP/aug-cc-pVDZ level. Modes with activity below 0.001~\AA$^4$/amu are omitted. Frequencies are in cm$^{-1}$.}
  \label{tab:raman_findiff}
  \begin{tabular}{rrrr}
    \hline
    Frequency & Analytical & Numerical & Abs. diff. \\
    \hline
    228.37 & 0.7229 & 0.7229 & 0.0000 \\
    355.13 & 4.5350 & 4.5350 & 0.0000 \\
    448.84 & 4.6219 & 4.6219 & 0.0000 \\
    628.20 & 2.5376 & 2.5376 & 0.0000 \\
     936.60 & 1.8509 & 1.8509 & 0.0000 \\
     946.76 & 37.4046 & 37.4046 & 0.0000 \\
     970.66 & 37.0721 & 37.0721 & 0.0000 \\
     1034.15 & 6.1633 & 6.1633 & 0.0000 \\
     1222.00 & 277.8066 & 277.8067 & 0.0001 \\
     1314.26 & 12.7587 & 12.7587 & 0.0000 \\
     1329.53 & 7.5883 & 7.5883 & 0.0000 \\
     1431.89 & 61.4968 & 61.4972 & 0.0004 \\
     1670.03 & 37.4660 & 37.4659 & 0.0001 \\
     1748.25 & 1942.2960 & 1942.2957 & 0.0002 \\
     3162.74 & 68.2469 & 68.2470 & 0.0001 \\
     3166.67 & 474.5051 & 474.5052 & 0.0001 \\
     3176.31 & 325.2244 & 325.2244 & 0.0000 \\
     3262.09 & 0.0307 & 0.0307 & 0.0000 \\
     3262.11 & 219.7894 & 219.7896 & 0.0002 \\
    \hline
  \end{tabular}
\end{table}

We validate the analytical implementation of RR activities against numerical derivatives of the CPP polarizability for the specific case of THT, computed with a four-point central difference formula and Cartesian displacements of 0.001~bohr. The analytical-numerical comparison is reported in Tab.~\ref{tab:raman_findiff} and is performed at the CAM-B3LYP/aug-cc-pVDZ level, using $\omega=4.90$~eV (absorption maximum) with $\Gamma = 0.1$~a.u. For such a comparison, the XC contributions are integrated on a molecular grid with Becke partitioning, a second-kind Gauss--Chebyshev radial quadrature with a threshold of $10^{-6}$, and angular quadratures of order up to 30 ($\sim 1.9\times10^{5}$ points). The SCF is converged to $10^{-11}$~a.u. in the energy and $5\times10^{-11}$ in the residual, and all response equations to a residual of $10^{-11}$. Tab.~\ref{tab:raman_findiff} shows that the analytical and numerical activities agree within $4\times10^{-4}$~\AA$^4$/amu, the largest difference being found for the mode at 1431.89~cm$^{-1}$. The agreement holds over the whole range of activities, which span more than four orders of magnitude, and the residual differences are compatible with the accuracy of the finite-difference reference.\cite{giovannini2017polarizable} Remarkably, the analytical procedure reduces the computational cost by a factor of about 56 with respect to the 168 displaced calculations required by the four-point formula (performed on 16 threads of an Intel Xeon 6761P processor with 256 GB of RAM).

Finally, we point out that the calculation of Raman spectra through our analytical implementation is only slightly more computationally demanding with respect to the far-from-resonance Raman (FFR, without damping). To demonstrate this, we compute FFR and RR spectra of THT and anthracene at an incident wavelength of 1064~nm, which is far from resonance in both cases (see Figs.~S4 and S9 in the SI). For both systems, the resulting RR and FFR profiles are identical independently of the density functional approximation exploited, and the RR calculations take only 1.40 (PBE0) and 1.26 (CAM-B3LYP) times the wall time of the FFR ones for THT, and 1.32 (PBE0) and 1.18 (CAM-B3LYP) for anthracene. 

\section{Results and discussion} \label{sec:results}

\subsection{\textit{trans}-1,3,5-Hexatriene} \label{subsec:tht}

\begin{figure}[!htbp]
    \centering
    \includegraphics[width=0.5\linewidth]{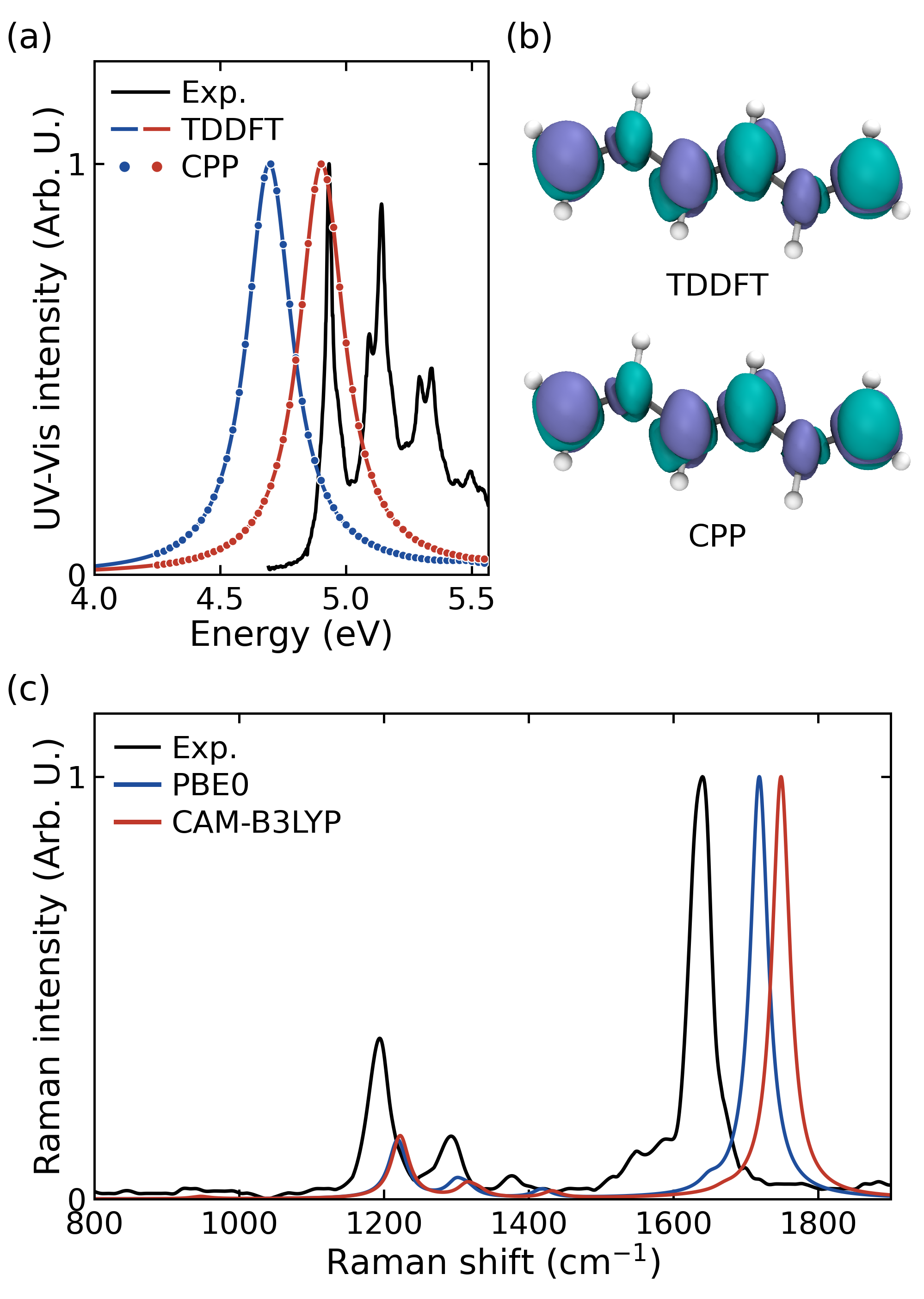}
    \caption{(a) TDDFT and CPP absorption spectra of THT (PBE0 and CAM-B3LYP/aug-cc-pVDZ) compared with the experimental spectrum digitized from Ref.~\citenum{myers_excited-state_1989}. (b) CAM-B3LYP TDDFT (top) and CPP (bottom) S$_0 \rightarrow$ S$_1$ transition densities (isovalue 0.003 a.u.; positive and negative lobes in purple and teal, respectively). (c) PBE0 and CAM-B3LYP RR spectra compared with experiment recorded at 251.2~nm (digitized from Ref.~\citenum{myers_excited-state_1989}). Lorentzian broadening, FWHM = 30~cm$^{-1}$.}
    \label{fig:tht}
\end{figure}

The first studied system is \textit{trans}-1,3,5-hexatriene. To validate the CPP implementation, we compute the absorption spectrum from the imaginary part of the CPP polarizability, with both the PBE0 and CAM-B3LYP functionals (Fig.~\ref{fig:tht}a). For each CPP scan, the polarizability is evaluated from 4.25 to 7.75~eV in steps of 0.025~eV. Each CPP spectrum is then compared with the corresponding TDDFT spectrum, which is broadened by using a Lorentzian bandshape with full width at half maximum FWHM $=0.008$~a.u., i.e., twice the CPP damping $\Gamma$.\cite{coriani2021} As can be noticed, the two spectra are almost perfectly superimposed, demonstrating the correct implementation of CPP linear response. For both functionals, the computed maximum corresponds to the S$_0 \rightarrow$ S$_1$ vertical excitation, and it is located at about $4.69~\mathrm{eV}$ and $4.90~\mathrm{eV}$, at the PBE0 and CAM-B3LYP levels, respectively. Fig. \ref{fig:tht}a also reports the experimental spectrum digitized from Ref. \citenum{myers_excited-state_1989}. The experimental band has a maximum at about $4.93~\mathrm{eV}$, which is experimentally assigned to the first electronic transition to the $^1\mathrm{B_u^+}$ state.\cite{myers_excited-state_1989} Two further vibronic peaks appear at about $5.15$ and $5.34~\mathrm{eV}$. While the PBE0 absorption maximum is redshifted by about 0.2~eV with respect to the experimental value, CAM-B3LYP almost perfectly reproduces it. However, neither method can reproduce the vibronic progression, as only vertical excitations are considered.
In Fig.~\ref{fig:tht}b we graphically depict the TDDFT transition density of the $\mathrm{S}_0 \rightarrow \mathrm{S}_1$ excitation by using the corresponding TDDFT and CPP densities, computed at the CAM-B3LYP level (the corresponding PBE0 densities are given in Fig. S1 in the SI). The CPP density plot is obtained from the imaginary part of the first-order densities evaluated at the corresponding TDDFT excitation energy as:
\begin{equation}
    {\rho}^{\,\mathrm{CPP}}(\mathbf{r}) =
    \sqrt{\frac{\Gamma}{\xi_1}} \sum_{\kappa=x,y,z}
    u_{1,\kappa} \, \mathrm{Im}\, \rho^{\kappa}(\mathbf{r}),
    \label{eq:rho_cpp}
\end{equation}
where $\rho^{\kappa}(\mathbf{r})$ is the complex first-order density induced by an electric field along $\kappa$, $\xi_1$ is the largest eigenvalue of the imaginary part of the CPP polarizability, and ${u}_{1,\kappa}$ are the elements of the corresponding normalized eigenvector. For a single excitation, $\xi_1 = |\boldsymbol{\mu}_{0n}|^2/\Gamma$, and ${\rho}^{\,\mathrm{CPP}}$ reduces to the standard TDDFT transition density, up to an arbitrary sign. As expected, the two densities in Fig.~\ref{fig:tht}b are in excellent agreement and show that the transition is polarized in the molecular plane along the axis of the THT chain.

Fig.~\ref{fig:tht}c reports the RR spectra computed with PBE0 and CAM-B3LYP, together with the experimental spectrum recorded at 251.2 nm.\cite{myers_excited-state_1989} Each calculation is performed by using an external excitation corresponding to  the S$_0 \rightarrow$ S$_1$ transition of the corresponding functional. The two functionals provide the same overall picture. The most intense band at 1718 (PBE0) and 1749 cm$^{-1}$ (CAM-B3LYP) is due to the in-phase C=C stretching mode, in which the stretching of the C=C bonds, dominated by the central one, is combined with C--C stretching in opposite phase (see Fig. S2 in the SI). The second most intense band, at 1219 (PBE0) and 1222 cm$^{-1}$ (CAM-B3LYP), is due to the in-plane CH bending mode, combined with the in-phase stretching of the two C--C bonds. The weaker band at about 1302 (PBE0) and 1316 cm$^{-1}$ (CAM-B3LYP) is due to the overlap of modes involving the in-plane CH rocking, mainly localized on the CH groups adjacent to the terminal CH$_2$ groups, and on the two central CH groups. The weak band at 1418 (PBE0) and 1432 cm$^{-1}$ (CAM-B3LYP) is due to CH$_2$ scissoring mode. Finally, the shoulder of the most intense band, at 1649 (PBE0) and 1670 cm$^{-1}$ (CAM-B3LYP), is due to the C=C stretching mode in which the terminal and central C=C bonds stretch in opposite phase. The relative intensities predicted by the two functionals are similar, and the order of the three main bands is in agreement with the experiment digitized from Ref. \citenum{myers_excited-state_1989}, which is dominated by the C=C stretching band at 1635 cm$^{-1}$, followed by the C--C stretching band at 1192 cm$^{-1}$ and the CH rocking band at about 1290 cm$^{-1}$.\cite{myers_excited-state_1989} In fact, the order of the three bands is qualitatively reproduced by both functionals, although the relative intensities of the two weaker bands are underestimated. A slight discrepancy is also reported for the vibrational frequencies, which is expected, considering that we exploit the harmonic approximation and no anharmonicity is included in the calculations. Finally, the experimental bands observed at 1372 and 1548 cm$^{-1}$ are not present in the computed spectra, as they can be assigned to an overtone and a combination band, respectively,\cite{myers_excited-state_1989} while only fundamental transitions are included in our calculations.

Finally, we study the dependence of the RR spectrum as a function of the damping, which is reported in Fig.~S3 of the SI with $\Gamma$ ranging from 0.004 to 0.2~a.u. Up to $\Gamma = 0.01$~a.u., the relative intensities do not depend on the choice of $\Gamma$. For larger damping values, most of the weaker bands gain intensity. At $\Gamma = 0.2$~a.u., the relative intensity of the band at about 1220~cm$^{-1}$ increases for both functionals, and additional bands appear around 950~cm$^{-1}$. The CH rocking band follows a different trend, since it first decreases up to $\Gamma = 0.1$~a.u. and then increases again. These changes arise because such large damping values are no longer small compared to the excitation energy, so the response is no longer dominated by the resonance with S$_1$.

\subsection{Anthracene} \label{subsec:anth}

\begin{figure}[!htbp]
    \centering
    \includegraphics[width=0.5\linewidth]{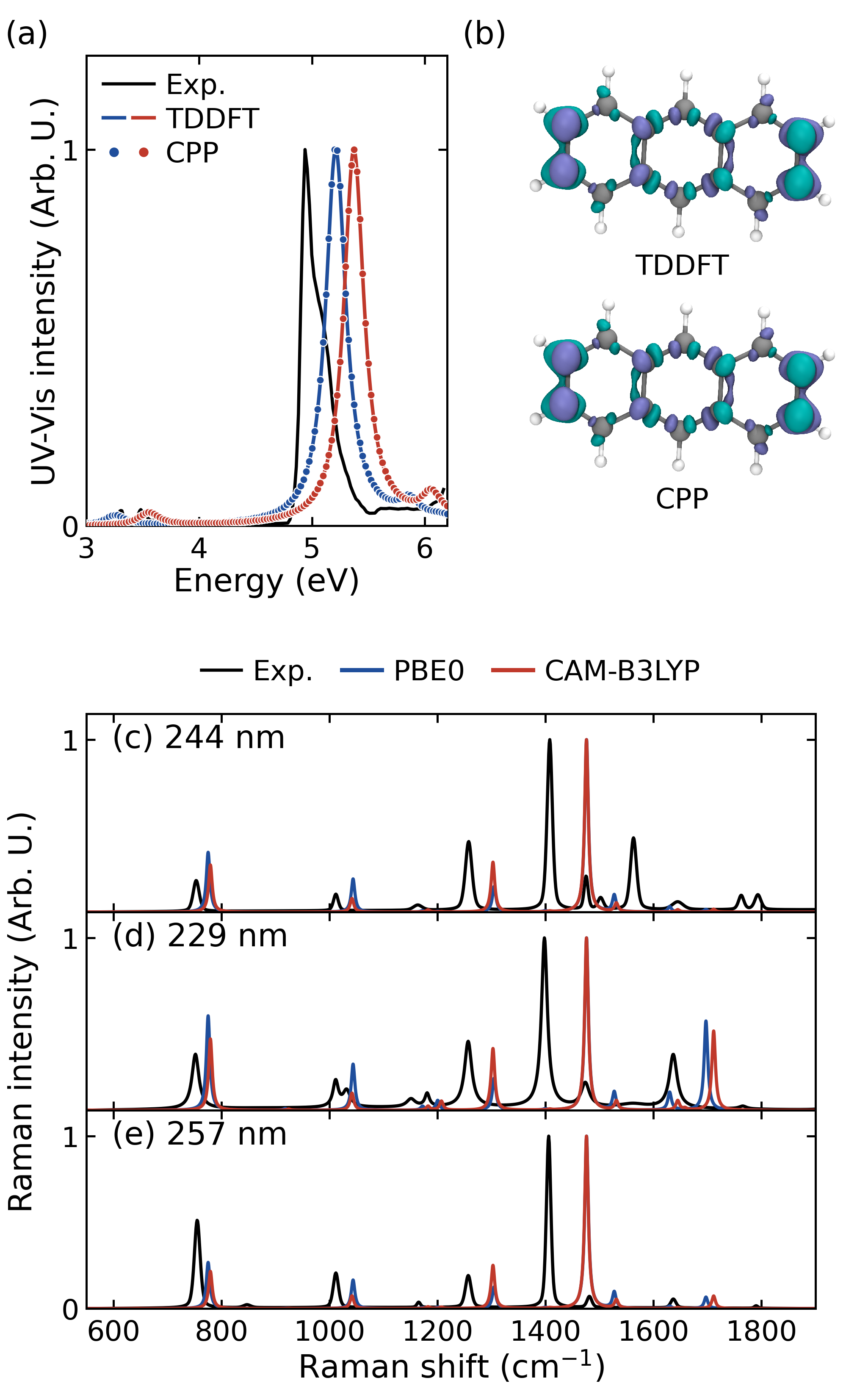}
    \caption{(a) TDDFT and CPP absorption spectra of anthracene (PBE0 and CAM-B3LYP/aug-cc-pVDZ) compared with the experimental spectrum digitized from Ref.~\citenum{efremov_strong_2006}. (b) CAM-B3LYP TDDFT (top) and CPP (bottom) S$_0 \rightarrow$ S$_7$ transition densities (isovalue 0.003 a.u.; positive and negative lobes in purple and teal, respectively). (c)-(e) PBE0 and CAM-B3LYP RR spectra compared with experiments recorded at (c) 244, (d) 229, and (e) 257~nm (digitized from Ref.~\citenum{efremov_strong_2006}). Computed incident wavelengths (PBE0/CAM-B3LYP): (c) 237.94/230.81, (d) 223.65/217.35, (e) 250.28/242.41~nm. Lorentzian broadening, FWHM = 8~cm$^{-1}$.}
    \label{fig:anth_cam-b3lyp}
\end{figure}

As a second test case, we consider a more complex and larger molecular system, such as anthracene. As for THT, we first compute the absorption spectrum by using TDDFT and the CPP implementation. Fig.~\ref{fig:anth_cam-b3lyp}a shows the CPP absorption spectra of anthracene, computed between 3.00 and 6.20~eV using steps of 0.025~eV, together with the TDDFT spectra obtained by Lorentzian broadening of the transitions with FWHM $= 2\Gamma$, i.e., 0.218 eV. Also in this case, we use PBE0 and CAM-B3LYP functionals, which provide an overall agreement over the whole spectrum. The spectrum is characterized by a weak band below 4.0 eV, associated with the S$_0 \rightarrow$ S$_1$ transition, which is located at 3.25 (PBE0) and 3.55~eV (CAM-B3LYP). An intense band at higher energies dominates the spectrum: this band is associated with the S$_0 \rightarrow$ S$_9$ transition with PBE0 (5.21~eV) and the S$_0 \rightarrow$ S$_7$ transition with CAM-B3LYP (5.37~eV). Both functionals also describe a weaker band due to the S$_0 \rightarrow$ S$_{13}$ transition, at 5.86 (PBE0) and 6.06~eV (CAM-B3LYP). The computed spectra are compared in Fig.~\ref{fig:anth_cam-b3lyp}a with the experimental spectrum of anthracene in methanol,\cite{efremov_strong_2006} which shows a weak band between 3.3 and 3.7~eV and its vibronic progression, an intense band with its maximum at 4.94~eV, and a weak absorption between about 5.5 and 6.1~eV. Although our simulations neglect solvent effects as in previous studies,\cite{ashtari-jafari_efficient_2022} the computed UV-Vis spectra are in good agreement with the experimental one, correctly reproducing the main experimental features, including the weak experimental absorption above 5.5~eV. The main discrepancy is the predicted blue shift of about 0.27 and 0.43 eV, respectively, which can be attributed to solvent effects. To characterize the electronic transition, in Fig.~\ref{fig:anth_cam-b3lyp}(b), the TDDFT transition density of the S$_0 \rightarrow$ S$_7$ transition is compared with the CPP density computed at the corresponding excitation energy, both obtained at the CAM-B3LYP level. The two densities are in excellent agreement and show that the transition is polarized in the molecular plane, along the longer side of the molecule. In particular, it represents a $\pi\rightarrow\pi^*$ transition. An equally good agreement is found for the S$_0 \rightarrow$ S$_9$ transition at the PBE0 level (see Fig.~S5 in the SI).

We now move to RR, which is graphically depicted in Fig.~\ref{fig:anth_cam-b3lyp}c, which reports the RR spectra computed in resonance with the most intense absorption band (237.9~nm for PBE0 and 230.8~nm for CAM-B3LYP), together with the experimental spectrum recorded at 244~nm.\cite{efremov_strong_2006} The normal modes are graphically depicted in Fig.~S6 in the SI. As for THT, the two functionals provide a similar picture. The most intense band, at 1476~cm$^{-1}$ for both functionals, is due to the totally symmetric C--C stretching mode of the ring framework. The band at 775 (PBE0) and 780~cm$^{-1}$ (CAM-B3LYP) is due to the totally symmetric ring breathing in which all the C--C bonds stretch in phase. The bands at 1305 (PBE0) and 1303~cm$^{-1}$ (CAM-B3LYP), and at 1527 (PBE0) and 1531~cm$^{-1}$ (CAM-B3LYP), are due to combination of in-plane CH bending with C--C stretching. The band at 1044 (PBE0) and 1042~cm$^{-1}$ (CAM-B3LYP) is due to the in-plane CH bending of the outer rings combined with the stretching of the corresponding C--C bonds. Finally, the weak band at 1630 (PBE0) and 1645~cm$^{-1}$ (CAM-B3LYP) is assigned to a C--C stretching of the outer rings. The two functionals provide a similar qualitative description of the relative intensities of the spectrum; however significant discrepancies are present, specifically for the bands at about 1040 cm$^{-1}$ and 1300 cm$^{-1}$. In fact, both computed spectra reproduce the main features of the experimental spectrum at 244~nm, which is dominated by the band at about 1405~cm$^{-1}$, followed by bands at about 1560, 1258, 1475, 753, and 1012~cm$^{-1}$.\cite{efremov_strong_2006} The discrepancies between the two functionals are reflected by the fact that CAM-B3LYP reproduces the experimental intensity order of the bands at about 1300, 780, and 1040~cm$^{-1}$, whereas PBE0 underestimates the intensity of the band at about 1300~cm$^{-1}$ relative to the other two. Both functionals slightly underestimate the relative intensities of the bands at about 1640 and 1530~cm$^{-1}$, which give the second and fourth most intense experimental bands. Also, both computed spectra do not show the experimental bands at about 1760 and 1790~cm$^{-1}$, which can be attributed to overtones or combination bands.

For anthracene, we also calculate the RR spectra at different wavelengths, chosen to mimic the experimental excitation wavelengths of 229 and 257~nm (Fig.~\ref{fig:anth_cam-b3lyp}d-e). For each functional, the incident frequency is shifted from the computed excitation energy of the most intense absorption band by the same amount as the experimental wavelengths differ from 244~nm. As expected, the absolute intensities of all modes generally decrease when moving off resonance. Remarkably, the computed relative intensities depend on the incident frequency. At 229~nm, the relative intensity of the mode at about 1700 cm$^{-1}$ (mode 56, corresponding  to a C--C stretching mode, see Fig.~S6 in the SI) increases by a factor of 28 with CAM-B3LYP and of 33 with PBE0 with respect to the most intense peak. This can be rationalized by considering that, by moving to higher energies, excited states with different symmetry can start to contribute in addition to the brightest state (S$_7$ with CAM-B3LYP, and S$_9$ with PBE0). In particular, the most intense modes in the RR spectrum have $A_g$ symmetry\cite{chakraborty_1996} and mainly involve the response along the main anthracene axis. Therefore, their intensity decreases when the incident light frequency moves away from the resonance with the bright state. The enhanced mode at about 1700 cm$^{-1}$ (see Fig. \ref{fig:anth_cam-b3lyp}d) instead has $B_{3g}$ symmetry\cite{chakraborty_1996}, and is antisymmetric with respect to the plane that contains the main axis of anthracene and is perpendicular to the molecular plane. At 229~nm, the CPP density induced by a field along the main axis is symmetric with respect to the plane containing the axis and perpendicular to the molecular plane, and resembles the transition density of the bright state, whereas that induced along the perpendicular in-plane axis is antisymmetric and resembles the transition density of S$_{13}$ (see Figs.~S7 and S8 in the SI). As a consequence, only modes that are antisymmetric with respect to the same plane, such as the enhanced mode at about 1700~cm$^{-1}$, can couple the two densities and gain intensity from S$_{13}$, while the $A_g$ modes lose intensity together with the resonance with the bright state. In Fig.~\ref{fig:anth_cam-b3lyp}e, we finally report the spectrum computed at 257~nm. In this case, the relative intensities of the main bands are almost unchanged with respect to those computed at 244~nm, showing that the spectral changes observed at shorter wavelengths are due to the higher-lying states that become accessible as the incident frequency approaches them. This also confirms that the analytical damped response formulation naturally captures how the RR spectrum evolves with the incident frequency, from regimes dominated by a single bright state to those in which a dense manifold of excited states can contribute to the intensities, without any explicit \textit{a priori} selection of the resonant states.

\subsection{Surface-Enhanced Raman Scattering: pyridine on Ag$_{20}$ clusters} \label{subsec:sers}

\begin{figure}[!htbp]
    \centering
    \includegraphics[width=0.95\linewidth]{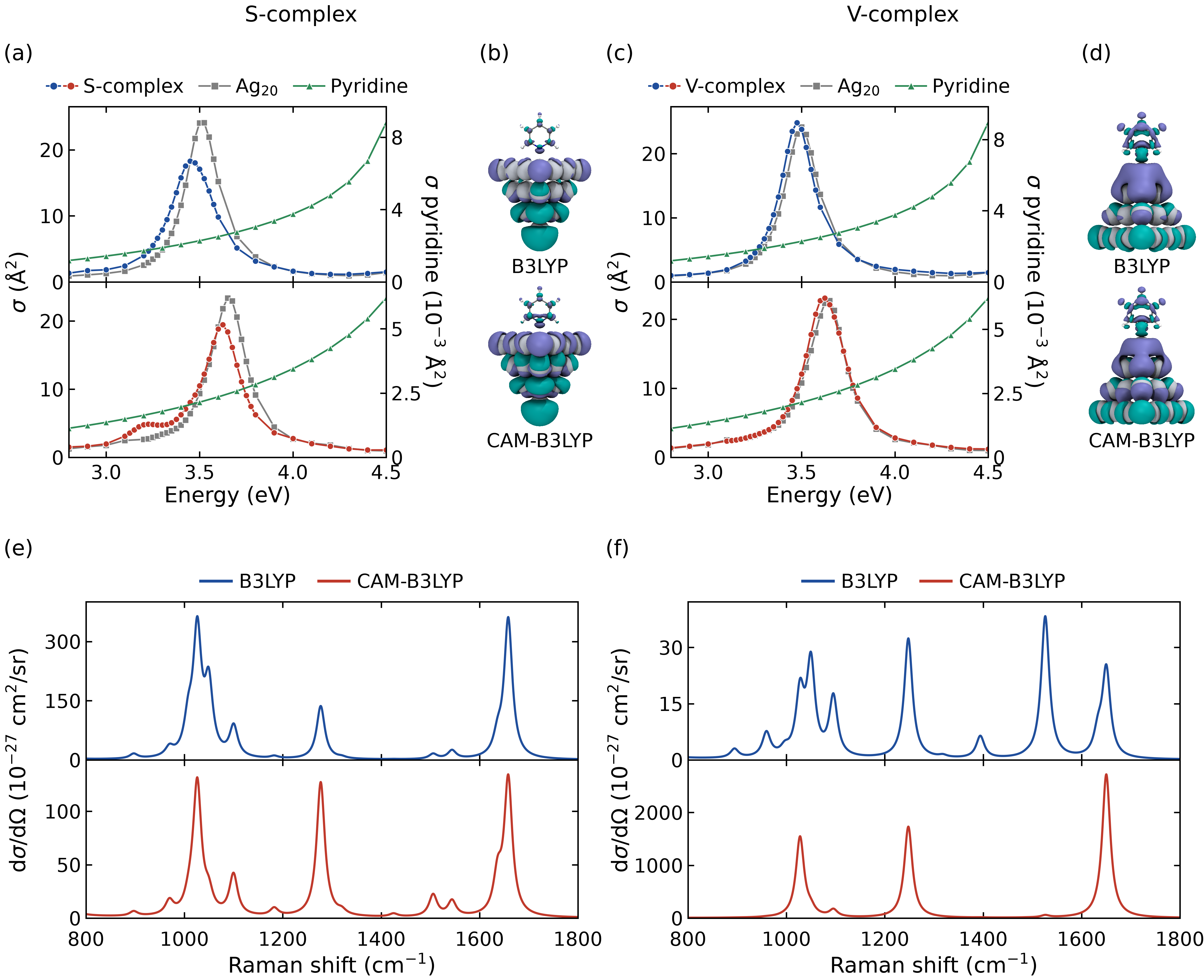}
    \caption{(a, c) B3LYP (top) and CAM-B3LYP (bottom)/aug-cc-pVDZ/LANL2DZ CPP absorption cross sections of the S-complex (a) and V-complex (c), Ag$_{20}$ and of pyridine in vacuo. (b, d) CPP densities at the resonance frequency (isovalue $3\times10^{-4}$ a.u.). (e, f) SERS spectra at 359.1 nm and 342.5 nm (e; S-complex, B3LYP and CAM-B3LYP, respectively), 356.8 nm and 342.8 nm (f; V-complex, B3LYP and CAM-B3LYP, respectively). FWHM = 20 cm$^{-1}$.}
    \label{fig:py_ag_complexes}
\end{figure}

We now move to pyridine adsorbed on the Ag$_{20}$ cluster, by considering the surface (S) and vertex (V) adsorption sites studied in Ref.~\citenum{jensen2006pyridine}. As in the previous cases, we first analyze the absorption spectra of the two complexes and the character of the excitations at the plasmon-like resonance. Fig.~\ref{fig:py_ag_complexes}a,c report the absorption spectra of the S- and V-complex, respectively, together with those of the isolated Ag$_{20}$ cluster and of the isolated pyridine, computed from the imaginary part of the CPP polarizability between 2.8 and 4.5~eV. In this case, we exploit the global hybrid B3LYP functional, in agreement with previous works on pyridine-Ag systems,\cite{lafiosca2023qm} and the range-separated CAM-B3LYP functional. The Ag$_{20}$ spectrum is dominated by a single intense plasmon-like band, at about 3.51~eV with B3LYP and 3.66~eV with CAM-B3LYP, consistent with Ref.~\citenum{jensen2006pyridine}. The same band dominates the spectrum of the S-complex, but it is redshifted to 3.45 (B3LYP) and 3.62~eV (CAM-B3LYP), and its intensity decreases by about 24\% and 17\%, respectively. In the V-complex, the band is instead almost unperturbed, since the maximum redshifts by about 0.02~eV with both functionals and the intensity changes by less than 5\%. The isolated pyridine does not show any absorption band in this energy range, and its cross section at the plasmon resonance is about four orders of magnitude smaller than that of the complexes. The origin of the main band of the spectra is clarified by the CPP densities computed at the corresponding maxima (Fig.~\ref{fig:py_ag_complexes}b,d). For both complexes and both functionals, the density induced by a field along the N--Ag direction is mostly localized on the cluster, with opposite signs on the side close to the molecule and on the opposite side of the cluster, as expected for a dipolar plasmon-like excitation. Remarkably, the two functionals provide almost the same densities, so that the character of the plasmon-like excitation does not depend on the choice of the functional. The only qualitative difference between B3LYP and CAM-B3LYP is the band at about 3.22~eV in the CAM-B3LYP spectrum of the S-complex, which is absent in the spectra of Ag$_{20}$ and of the V-complex. Such a band is associated with a charge-transfer (CT) excitation,\cite{jensen2006pyridine} (vide infra). For both systems, the absorption spectra and densities computed by using the 6-31+G* basis set for pyridine are reported in Fig.~S12 in the SI, providing the same physical picture.

The normal modes of pyridine in the two complexes are graphically depicted in Figs.~S10 and S11 in the SI. In the following, we refer to the frequencies of the S-complex, and we give those of the V-complex in parentheses when they differ significantly. Between 800 and 1800~cm$^{-1}$, the two ring breathing modes at 1026 and 1050~cm$^{-1}$ differ in the motion of the N atom, which moves toward the cluster in the former and remains almost fixed in the latter. Ring stretching modes are found at 1320, 1637 and 1658 (1650)~cm$^{-1}$, whereas C--H out-of-plane bendings are found between 897 and 1016~cm$^{-1}$. The in-plane C--H bendings are found at 1183, 1277 (1248) and 1425 (1394)~cm$^{-1}$, whereas at 1098, 1100, 1506 (1489) and 1544 (1526)~cm$^{-1}$ they are mixed with ring stretching. The two sites therefore give the same assignment, and the frequencies differ by less than 20~cm$^{-1}$, with the exception of the in-plane C--H bendings at 1277 and 1425~cm$^{-1}$, which are redshifted by about 30~cm$^{-1}$ in the V-complex. Remarkably, our assignment agrees with Ref.~\citenum{jensen2006pyridine}.

The SERS spectra computed at the maximum of the plasmon-like band of each complex and each functional are reported in Fig.~\ref{fig:py_ag_complexes}e,f, and the corresponding enhancement factors (EFs), computed with respect to pyridine in the gas phase, are given in Tab.~S1 in the SI. In the S-complex, the B3LYP spectrum (359.1~nm) is dominated by the ring stretching at 1658~cm$^{-1}$ and by the ring breathing at 1026~cm$^{-1}$ ($353 \times 10^{-27}$ and $313 \times 10^{-27}$~cm$^2$/sr), followed by the second ring breathing at 1050~cm$^{-1}$ and by the in-plane C--H bending at 1277~cm$^{-1}$. With CAM-B3LYP (342.5~nm), the ring stretching at 1658~cm$^{-1}$, the in-plane C--H bending at 1277~cm$^{-1}$ and the ring breathing at 1026~cm$^{-1}$ have instead similar intensities (between 122 and $128 \times 10^{-27}$~cm$^2$/sr), whereas the second ring breathing almost vanishes. The total intensities between 800 and 1800~cm$^{-1}$ are of the same order of magnitude ($1.3 \times 10^{-24}$ vs. $5.5 \times 10^{-25}$~cm$^2$/sr). A completely different picture arises for the V-complex. With B3LYP (356.8~nm), the spectrum shows several bands of comparable intensity, the most intense being the ring stretching coupled to the C--H bending at 1526~cm$^{-1}$, followed by the in-plane C--H bending at 1248~cm$^{-1}$, the ring breathing at 1050~cm$^{-1}$ and the ring stretching at 1650~cm$^{-1}$, all between 24 and $38 \times 10^{-27}$~cm$^2$/sr. With CAM-B3LYP (342.8~nm), the spectrum is dominated by three bands only, i.e. the ring stretching at 1650~cm$^{-1}$ ($2717 \times 10^{-27}$~cm$^2$/sr), the in-plane C--H bending at 1248~cm$^{-1}$ and the ring breathing at 1028~cm$^{-1}$, which together account for 95\% of the total intensity. In addition, the total intensity is about 36 times larger than with B3LYP ($6.3 \times 10^{-24}$ vs. $1.7 \times 10^{-25}$~cm$^2$/sr).

Despite these differences, among the modes that are not negligible in vacuo (bold in Tab.~S1 in the SI), the largest EFs between 800 and 1800~cm$^{-1}$ are found at the plasmon-like resonance for the in-plane C--H bending at 1277 (1248)~cm$^{-1}$ and for the ring stretching at 1658 (1650)~cm$^{-1}$. Their EFs range from about $5 \times 10^3$ to $7 \times 10^4$ in the S-complex and in the V-complex with B3LYP, and reach about $5 \times 10^5$ in the V-complex with CAM-B3LYP. The large difference between the two functionals in the V-complex may in principle be due to the choice of the incident frequency. In fact, each spectrum is computed at the absorption maximum given by each functional, however the SERS intensity strongly depends on the position of the incident frequency with respect to the resonance. To verify this point, we compute the SERS excitation profiles of the V-complex at four incident frequencies across the plasmon-like band (see Fig.~S15 in the SI), which only requires the solution of additional response equations in our formalism. Among the frequencies considered, the largest intensity is found at 3.475 (B3LYP) and 3.617~eV (CAM-B3LYP), i.e. at the frequencies exploited in Fig.~\ref{fig:py_ag_complexes}f. Therefore, the difference between the two functionals is not an artifact of the choice of the incident frequency. In addition, with CAM-B3LYP the relative intensities do not depend on the incident frequency, the ring stretching at 1650~cm$^{-1}$ accounting for about 43\% of the total intensity at all wavelengths, whereas with B3LYP the most intense band changes from the ring breathing at 1050~cm$^{-1}$ (362.0~nm) to the ring stretching coupled to the C--H bending at 1526~cm$^{-1}$ (356.8--346.8~nm). Such a behavior is not related to the character of the excitation, since the CPP densities obtained with the two functionals are almost identical. The two functionals differ, however, in the anisotropy of the polarizability tensor (Fig.~S15a,b in the SI). With B3LYP, the component along the N--Ag axis ($\alpha_{xx}$) and the perpendicular ones are almost degenerate over the whole band, whereas with CAM-B3LYP $\alpha_{xx}$ is blueshifted by 0.075~eV (3.675 vs. 3.600~eV). Consistently, the depolarization ratios of the three dominant CAM-B3LYP bands range between 0.36 and 0.40, i.e. close to the value of 1/3 expected when a single diagonal component contributes, whereas with B3LYP they range from 0.14 to 0.48. This suggests that, when $\alpha_{xx}$ is spectrally separated from the perpendicular components, the vibrations of pyridine modulate a single component of the tensor, thus yielding a much larger intensity.

\begin{figure}[!htbp]
    \centering
    \includegraphics[width=0.5\linewidth]{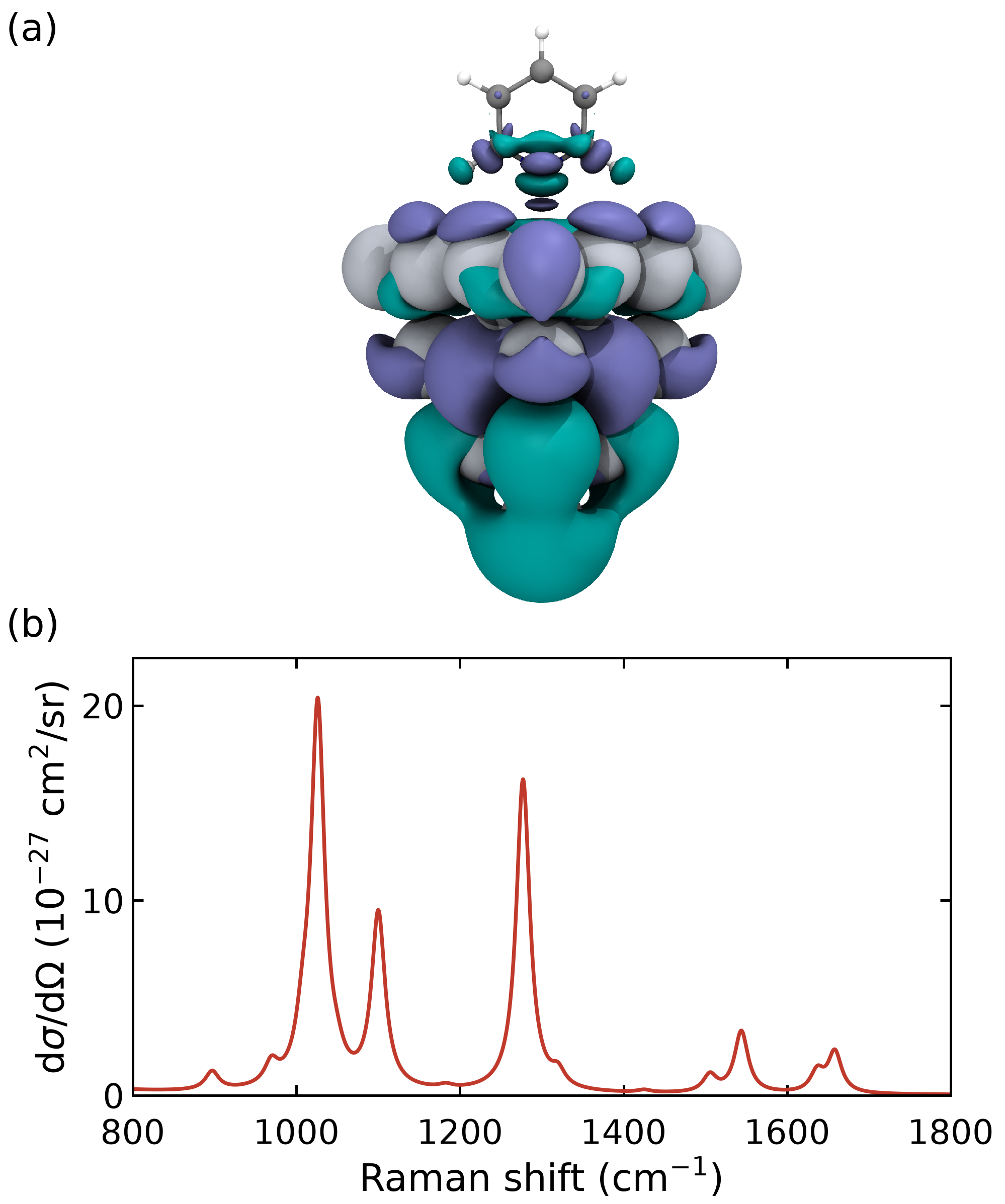}
    \caption{(a) CAM-B3LYP/aug-cc-pVDZ/LANL2DZ CPP density calculated at 384.9 nm (isovalue $1.8\times10^{-4}$ a.u.) and (b) the corresponding SERS spectrum (FWHM = 20 cm$^{-1}$).}
    \label{fig:s_complex_ct}
\end{figure}

We now move to the band found at 3.22~eV (384.9~nm) in the CAM-B3LYP absorption spectrum of the S-complex. The CPP density computed at this frequency is graphically depicted in Fig.~\ref{fig:s_complex_ct}a. The density induced by a field along the N--Ag direction is delocalized over the Ag$_{20}$ cluster and extends to the Ag--N region, whereas the response on the pyridine ring is small. Notice, however, that the band mainly originates from the components of the polarizability perpendicular to the N--Ag direction. In analogy with previous studies, we refer to it as a CT transition.\cite{jensen2006pyridine} The SERS spectrum computed in resonance with this band is reported in Fig.~\ref{fig:s_complex_ct}b. It is dominated by the ring breathing at 1026~cm$^{-1}$ and by the in-plane C--H bending at 1277~cm$^{-1}$, followed by the mixed C--H bending and ring stretching at 1100~cm$^{-1}$, and the total intensity is about nine times smaller than at the plasmon-like resonance of the same complex. The most evident difference with respect to the plasmon-like resonance is the almost complete quenching of the ring stretching at 1658~cm$^{-1}$, whereas the ring breathing at 1026~cm$^{-1}$, in which the N atom moves toward the cluster, becomes the most intense band between 800 and 1800~cm$^{-1}$. A similar spectrum is obtained with the 6-31+G* basis set (Fig.~S13 in the SI).

\begin{figure}[!htbp]
    \centering
    \includegraphics[width=0.5\linewidth]{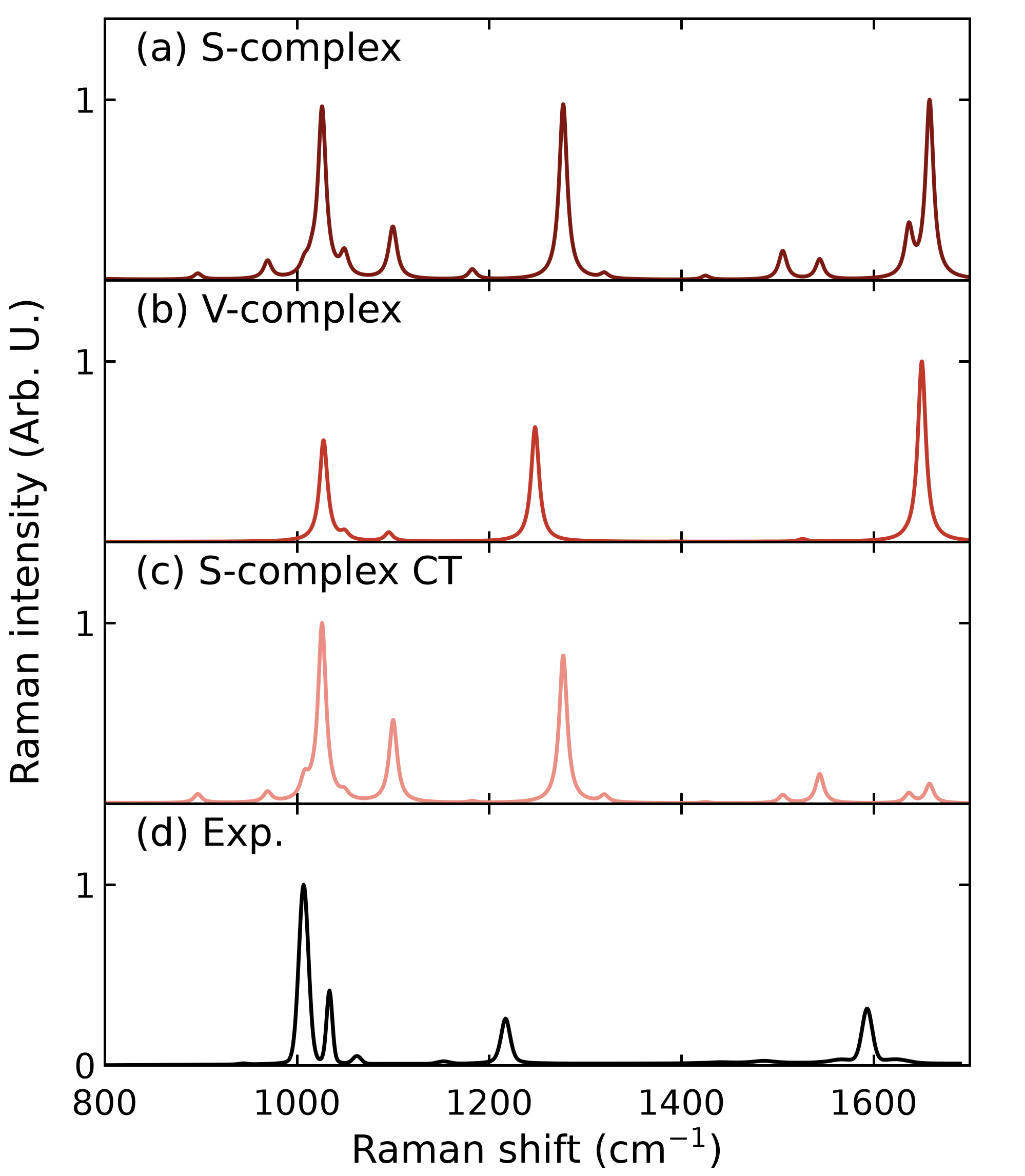}
    \caption{SERS spectra of the pyridine-Ag$_{20}$ S-complex (a, 342.5 nm), V-complex (b, 342.8 nm) and S-complex at the CT resonance (c, 384.9 nm), CAM-B3LYP, aug-cc-pVDZ basis for pyridine and LANL2DZ for Ag; Lorentzian broadening with FWHM = 10 cm$^{-1}$. (d) Experimental SERS spectrum of pyridine on Ag (532 nm, $-0.7$ V vs SCE) from Ref.~\citenum{golab1988}.}
    \label{fig:py_ag_sers_exp}
\end{figure}

Finally, Fig.~\ref{fig:py_ag_sers_exp} compares the spectra computed with CAM-B3LYP for the S- and V-complexes at the plasmon-like resonance (342.5 and 342.8~nm) and for the S-complex at the CT resonance (384.9~nm) with the experimental SERS spectrum of pyridine on silver digitized from Ref.~\citenum{golab1988}. The experimental spectrum is dominated by the ring breathing band at 1008~cm$^{-1}$, followed by a second ring breathing band at 1035~cm$^{-1}$, the ring stretching at 1594~cm$^{-1}$ and the in-plane C--H bending at 1218~cm$^{-1}$. The spectra computed at the plasmon-like resonance show three main bands, i.e. the ring breathing (1026~cm$^{-1}$), the in-plane C--H bending (1248--1277~cm$^{-1}$) and the ring stretching (1650--1658~cm$^{-1}$), and the computed frequencies are overestimated by up to about 65~cm$^{-1}$, as expected within the harmonic approximation. However, the relative intensities depend on the adsorption site and on the resonance conditions. At the plasmon-like resonance, the ring stretching is the most intense band in the V-complex, and it is comparable to the ring breathing and to the C--H bending in the S-complex, whereas it is overestimated with respect to the experiment in both cases. At the CT resonance, the ring breathing is the most intense band, in agreement with the experiment, but the ring stretching almost vanishes. Also, the second ring breathing (1050~cm$^{-1}$) is weak in all the computed spectra. The same conclusions hold for the 6-31+G* basis set (Fig.~S14 in the SI), although the relative intensity of the ring stretching in the S-complex is reduced. Such discrepancies can be associated with the fact that the experimental spectrum is recorded at 532~nm under electrochemical conditions ($-0.7$~V vs. SCE), and it likely results from an average over different adsorption sites on larger metal surfaces. Nevertheless, the minimal pyridine-Ag$_{20}$ model of the system correctly identifies the main experimental bands and their assignment.

\section{Conclusions} \label{sec:conclusions}

In this work, we have presented the analytical formulation and implementation of the nuclear derivatives of the damped polarizability within the CPP framework at the TDDFT level, which allow RR intensities to be computed in the short-time limit approximation. The derivation starts from the time-averaged quasienergy, which is first differentiated with respect to the nuclear coordinates and then twice with respect to the external fields, thus avoiding the computation of the response of the wavefunction to the nuclear displacements. In this way, the developed approach only requires the solution of the TD-CPKS equations at the complex incident frequency for the three Cartesian components of the electric field, which are anyway needed for the damped polarizability, and of six static second-order CPKS equations, one for each independent pair of field components.

We have applied the procedure to cases of increasing complexity, namely THT, anthracene, and pyridine adsorbed on Ag$_{20}$. For THT and anthracene, the computed RR spectra well reproduce the main bands of the experimental spectra. Specifically, for anthracene, the computed relative intensities depend on the excitation wavelength, and at shorter wavelengths, a higher-lying state (S$_{13}$) contributes to the selective enhancement of specific modes. Such an effect emerges naturally from the present approach, as the damped response implicitly accounts for all the excited states of the system. In contrast, state-by-state approaches would require identifying all the states that contribute at a given wavelength and computing the excited-state properties of each of them, which becomes particularly challenging in spectral regions with a high density of states. This is exemplified by the SERS spectra of pyridine adsorbed on a Ag$_{20}$ cluster for which plasmon-like excitations involve a large number of excited states. The computed relative RR intensities depend strongly on the adsorption site, on the type of electronic resonance, and on the exchange-correlation functional. Quantitative agreement with the experimental intensity pattern would require a statistical sampling of the adsorption configurations and larger, more realistic metal substrates; however, our simulations provide an overall good qualitative agreement with the experiment. 

Despite the intrinsic limitation due to the short-time approximation, which prevents the description of overtones, combination bands, and the vibronic structure of the excitation profiles, the developed method can naturally treat overlapping resonances, and reduces to common Raman in the non-resonant limit at only a slightly higher computational cost. It can therefore be safely employed whenever it is not known \textit{a priori} whether the incident frequency is in resonance with an electronic transition. Furthermore, we highlight that as for real analytical third energy derivatives for far-from-resonance Raman, the approach can be coupled to polarizable atomistic QM/MM and implicit  embeddings\cite{corni2001theoretical,giovannini2017polarizable,giovannini2025modeling,dundas2021harmonic,vester2025workflow} for the simulation of RR spectra in the condensed phase, and extended to multiscale QM/classical models of plasmonic substrates,\cite{payton2012discrete,payton2014hybrid,corni2001enhanced,lafiosca2023qm} thus allowing the treatment of the realistic metal nanostructures relevant to SERS. 

\section*{Data availability}
The data supporting the findings of this study are available on Zenodo at \url{https://doi.org/10.5281/zenodo.25544606}. The analytical RR implementation will be made publicly available in a future release of the open-source program $e^T$ (\url{https://gitlab.com/eT-program/eT}).  Prior to its public release, access can be granted by the corresponding author upon reasonable request.

\begin{acknowledgement}
This work has received funding from the European Research Council (ERC) under the European Union's Horizon Europe research and innovation programme (grant no. 101219149, project CHOPIN). Views and opinions expressed are however those of the authors only and do not necessarily reflect those of the European Union or ERC Executive Agency. Neither the European Union nor the granting authority can be held responsible for them.
\end{acknowledgement}

\begin{suppinfo}
Exchange-correlation contributions to the nuclear derivatives of the damped polarizability. Additional data and results for THT, Anthracene, and pyridine/Ag$_{20}$.
\end{suppinfo}

\bibliography{bibliography}

\end{document}